\documentclass[longbibliography,physrev,aps,twocolumn]{revtex4-2}

\usepackage[T1]{fontenc}
\usepackage{lmodern}
\usepackage{microtype}
\usepackage{amsmath,amssymb,bm,mathtools}
\usepackage{hyperref}
\hypersetup{
  colorlinks=true,
  linkcolor=blue,
  citecolor=blue,
  urlcolor=blue,
  pdftitle={Geometric factorization of spectral and eigenstate response at exceptional points}
}

\usepackage{dsfont} 

\newcommand{\EP}{\mathrm{EP}}
\newcommand{\Hop}{\hat{H}}
\newcommand{\Nop}{\hat{N}}
\newcommand{\Iop}{\mathds{1}}
\newcommand{\Pop}{\hat{P}}

\newcommand{\norm}[1]{||{#1}||}
\newcommand{\ket}[1]{\left|#1\right\rangle}
\newcommand{\bra}[1]{\left\langle#1\right|}
\newcommand{\braket}[2]{\left\langle #1\middle|#2\right\rangle}
\newcommand{\proj}[1]{\left|#1\right\rangle\!\left\langle#1\right|}
\newcommand{\ran}{\operatorname{ran}}
\newcommand{\Span}{\operatorname{span}}
\newcommand{\Order}{\mathcal{O}}
\newcommand{\Tr}{\operatorname{Tr}}

\newcommand{\defeq}{\mathrel{:=}}

\newcommand{\rem}[1]{}
\newcommand{\HL}[1]{#1}

\begin{document}

\title{Geometric factorization of spectral and eigenstate response at exceptional points}
\author{Jan Wiersig}
\affiliation{Otto von Guericke University Magdeburg, Faculty of Natural Sciences, Institute of Physics, Universit{\"a}tsplatz 2, 39106 Magdeburg, Germany}
\email{jan.wiersig@ovgu.de}
\date{\today}

\begin{abstract}
Exceptional points are degeneracies of non-Hermitian systems at which eigenvalues and their corresponding eigenstates coalesce. A perturbation of a system at such a point changes both the spectrum and the associated right eigenstates, as described by the spectral and eigenstate response strengths. \HL{We identify the geometric factor relating the leading spectral and eigenstate response strengths and express it in terms of the metric of unit-normalized right eigenstates. This metric quantifies the deformation of a normalized mode profile associated with a given eigenvalue displacement. The metric} remains finite at the exceptional point when the eigenvalue itself is used as the local coordinate, although the response to an external control parameter can diverge. \HL{The same geometry describes normalized mode profiles in quantum and classical wave systems. For prepared pure quantum states, the metric with respect to a control parameter determines the quantum Fisher information.}
\end{abstract}

\maketitle

\section{Introduction}
Exceptional points (EPs) are non-Hermitian degeneracies at which eigenvalues (eigenenergies or eigenfrequencies) and eigenvectors (eigenstates or modes) coalesce~\cite{Kato66,Heiss04,MA19}. Close to an EP of order $n$ (EP$_n$), a generic perturbation produces an eigenvalue splitting proportional to the $n$th root of the perturbation strength. This nonanalytic response has motivated sensing schemes in photonic and other open systems~\cite{Wiersig14b,COZ17,HHW17,Wiersig20c}. EPs have also been exploited for mode-selective lasing~\cite{HMH14}, asymmetric mode conversion by dynamical encircling~\cite{XMJ16,DMB16}, coherent absorption~\cite{SHR19}, and control of wave transport~\cite{XLJ23}. In many of these applications the spatial, polarization, or modal profile determines coupling to excitation and detection channels and can therefore be as important as the eigenvalue displacement itself.

\begin{figure}[ht]
\includegraphics[width=\columnwidth]{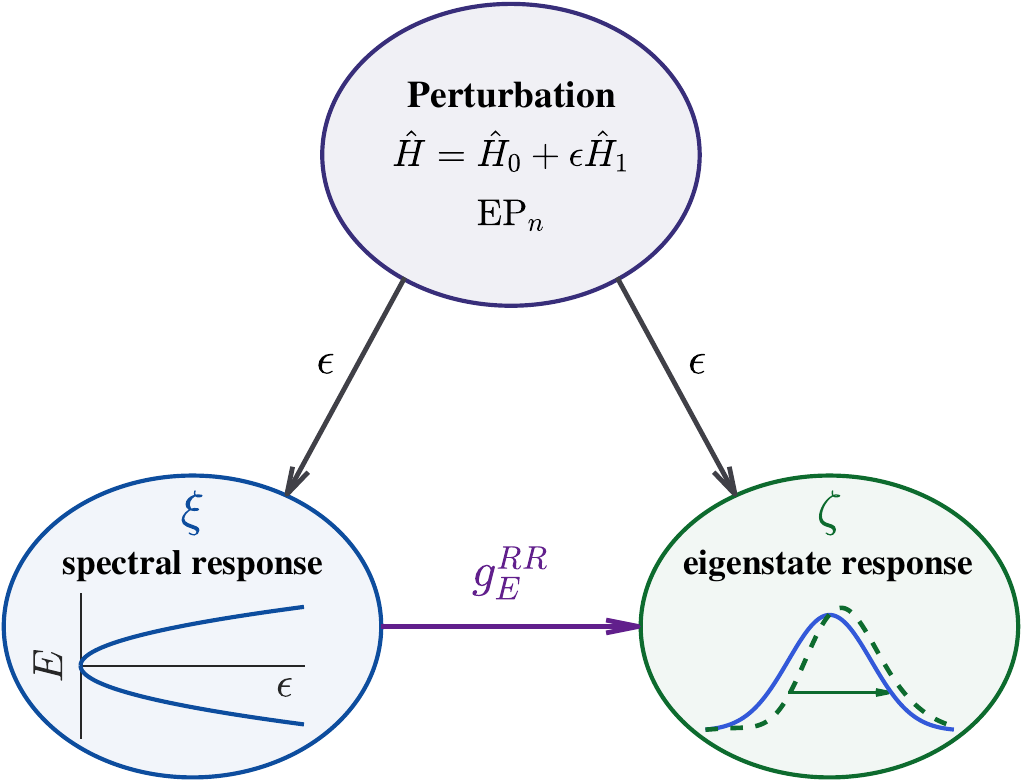}
\caption{Geometric factorization of spectral and eigenstate response at an exceptional point (EP) of order $n$. A perturbation $\epsilon\Hop_1$ changes the eigenvalues and deforms the normalized eigenstate profiles, with the leading responses characterized by $\xi$ and $\zeta$, respectively. The intrinsic metric $g_E^{RR}$ relates the two response strengths through Eq.~\eqref{eq:central-intro}.}
\label{fig:fig1}
\end{figure}

The spectral response strength $\xi$ and the eigenstate response strength $\zeta$ were introduced as intrinsic characteristics of the EP~\cite{Wiersig22}. The former quantifies the maximal leading eigenvalue displacement produced by a perturbation of fixed norm, while the latter quantifies the corresponding maximal change of the right eigenstate. The central result of this work is \HL{the geometric identification
of the factor relating these response strengths,}
\begin{equation}
 \zeta=\left(g_E^{RR}\right)^{n/2}\xi,
 \label{eq:central-intro}
\end{equation}
where $g_E^{RR}$ is the positive metric of the unit-normalized right eigenstate when the complex eigenvalue~$E$ is used as a local coordinate. Equation~\eqref{eq:central-intro} is an exact relation between the leading asymptotic response strengths. It applies to a single-block $\EP_n$, where $n$ eigenvalues and their corresponding eigenvectors coalesce into a single state, forming one $n\times n$ Jordan block.
The factorization separates two consecutive conversions: $\xi$ governs perturbation-to-eigenvalue response, whereas $g_E^{RR}$ governs eigenvalue-to-state-profile response. Their combination, $\zeta$, thus characterizes the overall perturbation-to-state-profile response, see Fig.~\ref{fig:fig1}. 
For higher-order EPs, $\xi$ and $\zeta$ can be tuned independently at the level of the Hamiltonian, in contrast to the reciprocal constraint at a second-order EP~\cite{Wiersig22}.

The geometric viewpoint is motivated by the normalization freedom of eigenstates. A right eigenstate of either a quantum or a classical non-Hermitian wave problem can be normalized to unity with respect to a fixed positive-definite inner product; unit normalization leaves only an arbitrary global phase. The corresponding phase-insensitive line element is the Fubini--Study metric~\cite{PV80}, which describes both pure quantum states and normalized complex mode profiles of classical waves.
Information geometry of non-Hermitian Hamiltonians and EPs has been considered previously \cite{BG13,SLB21,LLR21,HS24}. 
\HL{The relation between the two response strengths was previously expressed in terms of Jordan vectors~\cite{Wiersig22}. Here, we identify the squared norm entering that relation with the right-state metric $g_E^{RR}$ in the complex-eigenvalue coordinate. This identification gives the factor a direct physical meaning: $\sqrt{g_E^{RR}}$ measures the leading deformation of a normalized mode profile per eigenvalue displacement. It also separates the finite local geometry of the right eigenstates from their singular dependence on an external control parameter, thereby explaining the divergent control-parameter metric.}

Non-Hermiticity nevertheless contains more geometry than the right-state metric alone. Left and right eigenstates are distinct, and biorthogonal geometric quantities can govern observables different from those controlled by the positive right--right metric \cite{HOE24,YVH24}. At an EP the conventional biorthogonal normalization becomes singular because of left-right self-orthogonality~\cite{Moiseyev11}. Equation~\eqref{eq:central-intro} should therefore be understood as an exact relation between the leading right-state response strengths, not as a complete characterization of non-Hermitian geometry.

When the normalized right state is itself a prepared pure quantum state, the same metric determines the pure-state quantum Fisher information~\cite{BC94,Paris09}. For an effective non-Hermitian Hamiltonian or a classical wave experiment, measurable Fisher information additionally depends on preparation, input-output coupling, detection, gain, and noise~\cite{Langbein18,LC18,ZSH19,HKC22,CJL19,DWC23,WR26}. We keep this measurement-theoretic connection deliberately secondary to the intrinsic response factorization.

The paper is organized as follows. Section~\ref{sec:responses} uses the established leading spectral coefficient, derives the eigenstate response, and distinguishes actual, directional, and optimal response strengths. Section~\ref{sec:intrinsic-metric} identifies $g_E^{RR}$ as the metric of unit-normalized right states and briefly delimits the right--right sector from broader non-Hermitian geometry. Section~\ref{sec:fisher} discusses the singular pullback to a regular control parameter and the connection to Fisher information. Section~\ref{sec:examples} illustrates second- and higher-order EPs and Section~\ref{sec:conclusion} presents the conclusions.
Appendix~\ref{app:mp} summarizes the Moore--Penrose inverse, Appendix~\ref{app:matrix} gives a matrix-only formulation of the metric, and Appendix~\ref{app:jordan} proves equivalence to the original Jordan-vector formulation.

\section{Spectral and eigenstate response}
\label{sec:responses}
\HL{This section establishes the response-strength factorization announced in Eq.~\eqref{eq:central-intro}. We first determine the leading eigenvalue displacement produced by a specified perturbation and the largest response attainable at fixed perturbation norm (Sec.~\ref{sec:responsesA}). We then determine how much the corresponding right eigenstate deforms for a given eigenvalue displacement (Sec.~\ref{sec:responsesB}). Combining these results separates the dependence on the perturbation from a conversion factor fixed by the unperturbed EP.}

We consider an $n\times n$ unperturbed Hamiltonian $\Hop_0$ exhibiting a single-block $\EP_n$ with the defective eigenvalue~$E_{\EP}$. Let $\Iop$ denote the identity operator and define the shifted Hamiltonian
\begin{equation}
 \Nop\defeq\Hop_0-E_{\EP}\Iop,
 \label{eq:nilpotent}
\end{equation}
which is a nilpotent operator of index $n$~\cite{Wiersig22}; hence, $\Nop^n=0,$ but $\Nop^{n-1}\neq0$. All operators, norms, and optimizations in this paper are understood on this $n$-dimensional Hilbert space. The geometric multiplicity is one. The unit-normalized coalesced right eigenstate~$\ket{\psi_{\EP}}$ of the Hamiltonian obeys
\begin{align}
 \Nop\ket{\psi_{\EP}}&=0,\\
 \ker\Nop&=\Span\{\ket{\psi_{\EP}}\}
\end{align}
with normalization $\norm{\psi_{\EP}}_2=1$.
All vector norms here are defined by a fixed, parameter-independent, positive-definite inner product, with $\norm{x}_2\defeq\sqrt{\braket{x}{x}}$. The induced spectral norm of an operator $\hat{A}$ is~\cite{HJ13}
\begin{equation}
 \norm{\hat{A}}_2\defeq
 \max_{\norm{x}_2=1}\norm{\hat{A}\ket{x}}_2 .
 \label{eq:spectral-norm}
\end{equation}
Following the usual convention, we use the same notation $\norm{\cdot}_2$ for the vector norm and the spectral operator norm; the argument makes clear which is meant. The resulting metric is intrinsic once this physical inner product has been fixed; it is invariant under unitary basis changes but not under transformations that change the inner product.

\HL{For applications to classical wave systems, $\hat H_0$ is understood as a finite-dimensional effective Hamiltonian describing an isolated group of coalescing modes. Such a description may be obtained from coupled-mode theory or from a reduction to an isolated finite-dimensional spectral subspace~\cite{Kato66}. It must reproduce the leading spectral and normalized mode-profile responses, with the physical inner product and the perturbation norm represented consistently. The nilpotent operator~\eqref{eq:nilpotent} and its Moore--Penrose inverse used below refer to this finite-dimensional space.}

Consider the perturbed Hamiltonian
\begin{equation}
 \Hop(\epsilon)\defeq\Hop_0+\epsilon\Hop_1.
\end{equation}
Here $\Hop_1$ is a perturbation operator with the same dimension as $\Hop_0$, and $\epsilon>0$ is a dimensionless perturbation strength. For the response calculation we use the overlap-normalized representative of Ref.~\cite{Wiersig22},
\begin{equation}
 \ket{\psi_j}=\ket{\psi_{\EP}}+\ket{\Delta\psi_j},
 \qquad
 \braket{\psi_{\EP}}{\Delta\psi_j}=0.
 \label{eq:original-state-ansatz}
\end{equation}
\HL{This convention fixes the otherwise arbitrary complex scale of the eigenvector and isolates the profile deformation in the orthogonal correction $|\Delta\psi_j\rangle$. The representative $|\psi_j\rangle$ is not unit normalized; the corresponding unit-normalized right eigenstate is
introduced in Sec.~\ref{sec:intrinsic-metric}.}

For a generic perturbation the eigenvalue displacement is
\begin{equation}
 \delta E_j\defeq E_j-E_{\EP}
 =\epsilon^{1/n}\Delta E_j+\Order(\epsilon^{2/n}),
 \label{eq:original-energy-ansatz}
\end{equation}
where $\Delta E_j$ is the leading Puiseux coefficient \cite{Kato66} and $\Order(\epsilon)$ denotes a quantity whose magnitude is bounded by a positive constant times $|\epsilon|$ as $\epsilon\to0$.

\subsection{Actual, directional, and optimal spectral response}
\label{sec:responsesA}
Introduce the perturbation-dependent scalar
\begin{equation}
 \gamma(\Hop_1)\defeq\Tr(\Nop^{n-1}\Hop_1).
 \label{eq:gamma-definition}
\end{equation}
The coefficient governing the leading $n$th-root splitting was derived in Ref.~\cite{Wiersig22c}. In the present notation, the eigenvalue branches approaching the EP satisfy
\begin{equation}
 \delta E_j^n=\epsilon\gamma(\Hop_1)+o(\epsilon).
 \label{eq:exact-spectral-coefficient}
\end{equation}
$o(\epsilon)$ denotes a quantity that goes to zero faster than $\epsilon$ as $\epsilon\to0$. The condition $\gamma(\Hop_1)\neq0$ defines the generic case. If it vanishes, the leading $n$th-root term is absent and the splitting is governed by higher-order coefficients and by the structure of the perturbation; distinct nongeneric patterns have been analyzed in Refs.~\cite{DG12,GKR25,WY25}. Thus $\gamma(\Hop_1)$ is the actual leading spectral coefficient for a specified generic perturbation, while the response strengths introduced below describe the response per unit perturbation norm and its optimal upper bound.

Following Ref.~\cite{Wiersig22}, define the spectral response strength
\begin{equation}
 \xi\defeq\norm{\Nop^{n-1}}_2.
 \label{eq:xi}
\end{equation}
For a single nilpotent block, $\Nop^{n-1}$ has rank one and range $\Span\{\ket{\psi_{\EP}}\}$. Hence,
\begin{equation}
\Nop^{n-1}=\xi\ket{\psi_{\EP}}\bra{v},
 \label{eq:Nn-1rank1}	
\end{equation}
with unit vector $\ket{v}$. Substituting the rank-one form into Eq.~\eqref{eq:gamma-definition} and using $\Tr(\ket{a}\bra{b}\hat{A})=\bra{b}\hat{A}\ket{a}$ gives
\begin{equation}
 \gamma(\Hop_1)=\xi\bra{v}\Hop_1\ket{\psi_{\EP}}.
\end{equation}
\HL{The directional spectral response strength characterizes the response for a fixed perturbation direction, specified by $\hat H_1$ up to an overall nonzero scale. It is obtained by normalizing the magnitude of the leading spectral coefficient by the perturbation norm,}
\begin{equation}
 \xi[\Hop_1]\defeq
 \frac{|\gamma(\Hop_1)|}{\norm{\Hop_1}_2}.
 \label{eq:directional-xi}
\end{equation}
The optimal response strength is obtained by maximizing over all perturbation directions,
\begin{equation}
 \xi=\sup_{\Hop_1\neq0}\xi[\Hop_1].
 \label{eq:xi-supremum}
\end{equation}
For a specified perturbation, $|\gamma(\hat H_1)|$ is the leading spectral coefficient. Dividing by the perturbation norm gives the directional strength $\xi[\hat H_1]$, while maximizing over directions gives $\xi$. Combining $|\gamma(\Hop_1)|\leq\xi\norm{\Hop_1}_2$ with Eq.~\eqref{eq:exact-spectral-coefficient} gives
\begin{equation}
 |\delta E_j|^n
 \leq\epsilon\norm{\Hop_1}_2\,\xi+o(\epsilon).
 \label{eq:spectral-bound}
\end{equation}
\HL{For unrestricted complex perturbations of prescribed spectral norm $h>0$, this bound is sharp. The rank-one perturbation
\begin{equation}
	\hat H_1^{\mathrm{opt}}
	:= h\,|v\rangle\langle\psi_{\mathrm{EP}}|
	\label{eq:optimal-perturbation}
\end{equation}
satisfies $\|\hat H_1^{\mathrm{opt}}\|_2=h$ and $\gamma(\hat H_1^{\mathrm{opt}})=h\xi$, and therefore attains $\xi[\hat H_1^{\mathrm{opt}}]=\xi$. The dyad $|v\rangle\langle\psi_{\mathrm{EP}}|$ specifies a dimensionless direction of unit spectral norm, while $h$
has the same physical units as $\hat H_0$. The actual perturbation $\epsilon\hat H_1^{\mathrm{opt}}$ thus has spectral norm $\epsilon h$, with $\epsilon$ remaining dimensionless. Equation~\eqref{eq:optimal-perturbation} establishes the optimum over unrestricted complex perturbations in Eq.~\eqref{eq:xi-supremum}, thereby justifying the superscript ``opt''. The corresponding operator, however, need not be physically accessible. 
	
Interestingly, Hermiticity alone does not lower this optimum when
arbitrary Hermitian perturbations are allowed. Equation~\eqref{eq:Nn-1rank1}, together with $\hat N^{n-1}|\psi_{\mathrm{EP}}\rangle=0$, implies $\langle v|\psi_{\mathrm{EP}}\rangle=0$. For the same $h>0$, the Hermitian perturbation
\begin{equation}
	\hat H_{1,\mathrm{H}}^{\mathrm{opt}}
	:= h\left(
	|v\rangle\langle\psi_{\mathrm{EP}}|
	+
	|\psi_{\mathrm{EP}}\rangle\langle v|
	\right)
	\label{eq:hermitian_optimizer}
\end{equation}
has spectral norm $\|\hat H_{1,\mathrm{H}}^{\mathrm{opt}}\|_2=h$ and satisfies $\gamma(\hat H_{1,\mathrm{H}}^{\mathrm{opt}})=h\xi$, so with Eq.~\eqref{eq:directional-xi} it attains the optimum in Eq.~\eqref{eq:xi-supremum}.}

\subsection{Eigenstate response and universal tangent}
\label{sec:responsesB}
\HL{We now determine the orthogonal eigenstate change associated with a given eigenvalue displacement. The Moore--Penrose inverse provides a way to obtain this change while enforcing the normalization condition
in Eq.~\eqref{eq:original-state-ansatz}.}

The operator $\Nop$ is singular and has no ordinary inverse. We denote its Moore--Penrose inverse by $\Nop^+$; it selects, for a vector in $\ran\Nop$, the unique preimage in $(\ker\Nop)^\perp$, equivalently the preimage of minimum norm \cite{Penrose55,BG03}. Its relevant properties are summarized in Appendix~\ref{app:mp}. Since $\ket{\Delta\psi_j}\perp\ker\Nop$, one has $\Nop^+\Nop\ket{\Delta\psi_j}=\ket{\Delta\psi_j}$. Applying $\Nop^+$ to the eigenvalue equation of $\Hop$ after insertion of Eq.~\eqref{eq:original-state-ansatz} therefore gives
\begin{multline}
 \left(\Iop-\delta E_j\Nop^+
 +\epsilon\Nop^+\Hop_1\right)
 \ket{\Delta\psi_j}\\
 =\delta E_j\Nop^+\ket{\psi_{\EP}}
 -\epsilon\Nop^+\Hop_1\ket{\psi_{\EP}}.
 \label{eq:exact-pseudoinverse-relation}
\end{multline}
The operator multiplying $|\Delta\psi_j\rangle$ approaches the identity and is therefore invertible for sufficiently small $\epsilon$. Expanding its inverse and using $\epsilon=\Order(|\delta E_j|^n)$ gives
\begin{equation}
 \ket{\Delta\psi_j}
 =\delta E_j\Nop^+\ket{\psi_{\EP}}
 +\Order(|\delta E_j|^2).
 \label{eq:pseudoinverse-state-response}
\end{equation}
Equation~\eqref{eq:pseudoinverse-state-response} has an important branch-independent consequence. Although the eigenstates are nonanalytic functions of the regular parameter $\epsilon$, they have a finite tangent when the eigenvalue displacement is used as the local coordinate. All generic branches share the universal right-eigenstate tangent
\begin{equation}
 \lim_{E_j\rightarrow E_{\EP}}
 \frac{\ket{\Delta\psi_j}}{E_j-E_{\EP}}
 =\Nop^+\ket{\psi_{\EP}}.
 \label{eq:universal-tangent}
\end{equation}
This tangent is fixed entirely by the unperturbed Hamiltonian at the EP and is independent of the perturbation direction. At leading order the branches and perturbations differ only through the complex scalar $\delta E_j$. This universal tangent is not in conflict with the linear independence of the perturbed eigenvectors for a generic perturbation and sufficiently small nonzero $\epsilon$. Their coefficients $\delta E_j$ are branch dependent, and for $n>2$ higher powers of $\delta E_j$ provide the additional directions required for full linear independence; rank is lost only in the limit $\epsilon\to0$.

\HL{The norm of the universal tangent~\eqref{eq:universal-tangent} gives the leading profile deformation per eigenvalue displacement. Its square determines the factor relating the two response strengths, and Sec.~\ref{sec:intrinsic-metric} establishes its interpretation as a right-state metric. We therefore define
\begin{equation}
 g_E^{RR}\defeq\norm{\Nop^+\ket{\psi_{\EP}}}_2^2.
 \label{eq:gE}
\end{equation}
Here the superscript $RR$ denotes the right--right construction: inner products are formed from right-state variations and their Hermitian adjoints in the fixed physical inner product. The subscript $E$ indicates that the complex eigenvalue is used as the local coordinate. Equation~\eqref{eq:pseudoinverse-state-response} shows that $\sqrt{g_E^{RR}}$ measures the
leading deformation of the normalized right-state profile per unit eigenvalue displacement. Normalization to unity affects this deformation only at second order, as shown in Sec.~\ref{sec:intrinsic-metric}. That section also establishes that $g_E^{RR}$ is the coefficient of $|dE|^2$ in the phase-insensitive line element of the normalized right states at the EP.}

A formulation of $g_E^{RR}$ involving only the operator $\Nop$ is given in Appendix~\ref{app:matrix}. Equations~\eqref{eq:exact-spectral-coefficient} and \eqref{eq:pseudoinverse-state-response} give the actual leading eigenstate response for a specified perturbation,
\begin{equation}
 \norm{\Delta\psi_j}_2^n
 =\epsilon\left(g_E^{RR}\right)^{n/2}
 |\gamma(\Hop_1)|+o(\epsilon).
 \label{eq:exact-eigenstate-coefficient}
\end{equation}
If $\gamma(\Hop_1)=0$, Eq.~\eqref{eq:exact-spectral-coefficient} gives $|\delta E_j|=o(\epsilon^{1/n})$, and the exact relation~\eqref{eq:exact-pseudoinverse-relation} implies $\norm{\Delta\psi_j}_2^n=o(\epsilon)$. Such perturbations may nevertheless produce nontrivial splitting with different Puiseux exponents, determined by higher-order terms in the characteristic polynomial and by the allowed coupling structure~\cite{DG12,GKR25,WY25}.

Define the directional eigenstate response
\begin{equation}
 \zeta[\Hop_1]\defeq
 \frac{\left(g_E^{RR}\right)^{n/2}|\gamma(\Hop_1)|}
 {\norm{\Hop_1}_2}.
 \label{eq:directional-zeta}
\end{equation}
Equations~\eqref{eq:directional-xi} and \eqref{eq:directional-zeta} imply
\begin{equation}
 \zeta[\Hop_1]
 =\left(g_E^{RR}\right)^{n/2}\xi[\Hop_1].
 \label{eq:directional-factorization}
\end{equation}
The eigenstate response strength is the optimal coefficient
\begin{equation}
 \zeta\defeq\sup_{\Hop_1\neq0}\zeta[\Hop_1].
 \label{eq:zeta-supremum}
\end{equation}
Equation~\eqref{eq:exact-eigenstate-coefficient} is the actual response to a specified perturbation, $\zeta[\Hop_1]$ is the response per unit norm along its direction, and $\zeta$ is the smallest perturbation-independent coefficient in the corresponding upper bound. Consequently,
\begin{equation}
 \norm{\Delta\psi_j}_2^n
 \leq\epsilon\norm{\Hop_1}_2\,\zeta+o(\epsilon).
 \label{eq:eigenstate-bound}
\end{equation}
Since $g_E^{RR}$ is independent of the perturbation direction, taking the supremum in Eq.~\eqref{eq:directional-factorization} gives the important result
\begin{equation}
 \zeta=\left(g_E^{RR}\right)^{n/2}\xi.
 \label{eq:central}
\end{equation}
The dimensions provide a useful check: $[\xi]=[E]^{n-1}$, $[g_E^{RR}]=[E]^{-2}$, and $[\zeta]=[E]^{-1}$, where $[E]$ denotes the dimension of the spectral eigenvalue, such as energy, frequency, or propagation constant. For unrestricted complex perturbations the optimizer in Eq.~\eqref{eq:optimal-perturbation} also saturates the eigenstate coefficient. Appendix~\ref{app:jordan} proves that Eq.~\eqref{eq:central} is exactly equivalent to the original definition in terms of Jordan vectors~\cite{Wiersig22}.

Physical perturbations are often restricted by symmetry, reciprocity, locality, or a prescribed coupling topology~\cite{SK22,KKX22,GKR25}. For a set $\mathcal C$ of physically  admissible perturbation operators, define
\begin{align}
 \xi_{\mathcal C}&\defeq
 \sup_{\substack{\Hop_1\in\mathcal C\\\Hop_1\neq0}}\xi[\Hop_1],
 &
 \zeta_{\mathcal C}&\defeq
 \sup_{\substack{\Hop_1\in\mathcal C\\\Hop_1\neq0}}\zeta[\Hop_1],
 \notag\\
 \zeta_{\mathcal C}&=
 \left(g_E^{RR}\right)^{n/2}\xi_{\mathcal C}.
 \label{eq:structured-factorization}
\end{align}
\HL{The restricted strengths satisfy $\xi_{\mathcal C}\leq\xi$ and
$\zeta_{\mathcal C}\leq\zeta$. Because the directional factorization holds with the same $g_E^{RR}$ for every admissible perturbation, optimizing over
the restricted class preserves the geometric relation. The accessible response is therefore determined by $\xi_{\mathcal C}$ together with the intrinsic metric of the fixed unperturbed EP. If every admissible direction satisfies $\gamma(\hat H_1)=0$, then $\xi_{\mathcal C}=\zeta_{\mathcal C}=0$ at the generic response order. This does not exclude nonzero responses with different Puiseux exponents, as discussed above.}

\section{Right-state geometry}
\label{sec:intrinsic-metric}

\subsection{Unit-normalized right states}

The overlap-normalized representative $\ket{\psi_j}$ used in Sec.~\ref{sec:responses} is convenient for perturbation theory. For geometry we use the corresponding unit-normalized right eigenvector
\begin{equation}
 \ket{\phi_j}\defeq
 \frac{\ket{\psi_{\EP}}+\ket{\Delta\psi_j}}
 {\sqrt{1+\norm{\Delta\psi_j}_2^2}},
 \qquad
 \braket{\phi_j}{\phi_j}=1.
 \label{eq:normalized-state}
\end{equation}
Its remaining freedom is an arbitrary global phase, $\ket{\phi_j}\rightarrow e^{i\chi_j}\ket{\phi_j}$ with real $\chi_j$. This statement applies equally to a quantum state and to a complex right state of a classical wave system; the distinction enters only through physical interpretation.

For normalized right eigenvectors define the phase-insensitive line element
\begin{equation}
 ds_{RR}^2\defeq
 \braket{d\phi}{d\phi}-|\braket{\phi}{d\phi}|^2.
 \label{eq:rr-line-element}
\end{equation}
This is the Fubini--Study line element for normalized complex vectors after removal of their arbitrary overall phase~\cite{PV80,BG13}. For a classical wave mode, it measures deformation of the normalized complex profile. Its relation to quantum Fisher information applies when the vector represents a prepared pure quantum state.

Because normalization changes Eq.~\eqref{eq:pseudoinverse-state-response} only at second order, the infinitesimal variation at the EP can be written
\begin{equation}
 \ket{d\phi}
 =\Nop^+\ket{\psi_{\EP}}\,dE
 +i\,d\chi\,\ket{\psi_{\EP}}
 +o(|dE|),
 \label{eq:normalized-differential}
\end{equation}
where $d\chi$ is real. Since
\begin{equation}
 \bra{\psi_{\EP}}\Nop^+\ket{\psi_{\EP}}=0,
 \label{eq:mp-orthogonality-main}
\end{equation}
the second term of Eq.~\eqref{eq:rr-line-element} removes the phase contribution and gives
\begin{equation}
 ds_{RR}^2=g_E^{RR}|dE|^2+o(|dE|^2).
 \label{eq:metric-line-element}
\end{equation}
Writing $E = E_{\mathrm R}+iE_{\mathrm I}$,
\begin{equation}
 ds_{RR}^2
 =g_E^{RR}(dE_{\mathrm R}^2+dE_{\mathrm I}^2)+o(|dE|^2).
 \label{eq:metric-complex-plane}
\end{equation}
The finiteness of $g_E^{RR}$ expresses the fact that the complex eigenvalue, rather than the regular perturbation parameter, resolves the local branch-point singularity.

\HL{With the normalization of Eq.~\eqref{eq:rr-line-element}, the Fubini--Study distance between the normalized states is
\begin{equation}
	\theta_j
	:=
	\arccos\!\left|
	\langle\psi_{\mathrm{EP}}|\phi_j\rangle
	\right|,
	\qquad
	0\leq\theta_j\leq\frac{\pi}{2}.
 \label{eq:fs-angle-definition}
\end{equation}
An alternative convention uses the doubled distance $\Theta_j:=2\theta_j$, for which the overlap is written as $\cos(\Theta_j/2)$~\cite{BH01}. The corresponding line element squared is four times Eq.~\eqref{eq:rr-line-element}. For a two-level system, $\Theta_j$ is the central angle between the Bloch vectors, whereas $\theta_j$ is their geodesic distance in the radius-$1/2$ metric.}
Combining Eq.~\eqref{eq:fs-angle-definition} with Eqs.~\eqref{eq:original-state-ansatz} and~\eqref{eq:normalized-state} gives
\begin{equation}
 \tan\theta_j=\norm{\Delta\psi_j}_2.
 \label{eq:angle-original-response}
\end{equation}
Combining this equation with Eq.~\eqref{eq:pseudoinverse-state-response} yields
\begin{equation}
 \tan\theta_j
 =\sqrt{g_E^{RR}}\,|\delta E_j|+\Order(|\delta E_j|^2).
 \label{eq:angle-energy}
\end{equation}
This gives the operational expression
\begin{equation}
 g_E^{RR}
 =\lim_{E_j\rightarrow E_{\EP}}
 \frac{\tan^2\theta_j}{|E_j-E_{\EP}|^2}.
 \label{eq:gE-operational}
\end{equation}
For a classical wave realization, the three quantities $\xi$, $ g_E^{RR}$, and $\zeta$ can be determined separately. 
\HL{The spectral response strength $\xi$ can be extracted directly from full-wave simulations by the method of Ref.~\cite{KW25}, without explicitly constructing a coupled-mode Hamiltonian. For comparison with the present factorization, the extracted spectral response and the mode-profile metric must refer to a consistent description of the coalescing modes, including the physical inner product and the perturbations and norms represented in the effective Hamiltonian.}
Reference~\cite{LLR21} experimentally measured the divergent right-mode metric $g_{\lambda\lambda}^{RR,(j)}$ with respect to an external control parameter~$\lambda$ near an EP, rather than the finite eigenvalue-coordinate metric itself. If $\lambda$ is a regular real control parameter and the complex trajectory $E_j(\lambda)$ is measured simultaneously along a generic branch, the intrinsic metric follows from the pullback relation
\begin{equation}
 g_E^{RR}
 =\lim_{\lambda\rightarrow\lambda_{\EP}}
 \frac{g_{\lambda\lambda}^{RR,(j)}}
 {|dE_j/d\lambda|^2}.
 \label{eq:gE-from-control-metric}
\end{equation}
Alternatively, $g_E^{RR}$ follows directly from the limiting slope in Eq.~\eqref{eq:gE-operational}. The eigenstate response strength $\zeta$ can then be inferred from Eq.~\eqref{eq:central} or checked against the direct perturbation-to-profile response. 
\HL{The relative amplitudes and phases of the eigenmode can be
reconstructed by interferometric field measurements or, for
two-component polarization states, Stokes polarimetry, as
used in Ref.~\cite{LLR21}.
Alternatively, a calibrated coherent projection onto the
normalized EP reference profile determines the squared
overlap [see Eqs.~\eqref{eq:normalized-state} and~\eqref{eq:angle-original-response}]
\begin{equation}
	p_j := |\langle\psi_{\mathrm{EP}}|\phi_j\rangle|^2,
	\qquad
	\tan^2\theta_j = \frac{1-p_j}{p_j}.
	\label{eq:measured_overlap}
\end{equation}
For a prepared pure quantum state, $p_j$ is a projection
probability. For a classical field, it is the fraction of
power in the matched reference channel, provided that the
measurement implements the inner product used here.
Together with the complex eigenvalue displacement along
the same generic branch, this quantity determines
$g_E^{RR}$ through Eq.~\eqref{eq:gE-operational}.
Component intensities in a single fixed basis are generally
insufficient, whereas coherent projection converts relative-phase
information into a measurable intensity.
The relevant eigenmode must be isolated or reconstructed
using a calibrated model of excitation and detection,
since a driven field generally contains a superposition
of modes.}


An alternative protocol proposed for a two-level non-Hermitian system extracts the right--right quantum metric through periodic parameter modulation around a prepared stationary mode~\cite{MO26}. In that setting, the time-averaged excited-mode occupation depends on the product of the metric and the Petermann factor, together with a dynamical factor determined by the spectrum and driving frequency.

\subsection{Geometric factorization and right--right metric}
For a specified generic perturbation, the two stages are
\begin{align}
 |\delta E_j|^n
 &=\epsilon|\gamma(\Hop_1)|+o(\epsilon),
 \label{eq:directional-spectral-stage}\\
 \tan\theta_j
 &=\sqrt{g_E^{RR}}\,|\delta E_j|+\Order(|\delta E_j|^2).
 \label{eq:directional-geometric-stage}
\end{align}
The optimal root response amplitudes satisfy
\begin{equation}
 \zeta^{1/n}=\sqrt{g_E^{RR}}\xi^{1/n},
 \label{eq:root-factorization}
\end{equation}
which is the amplitude form of Eq.~\eqref{eq:central} and summarizes the optimized response.

\rem{Away from an EP, for a unit-normalized right state $\ket{R}$ define the right--right geometric tensor \cite{PV80,SLB21,HOE24}
\begin{equation}
 Q_{\mu\nu}^{RR}\defeq
 \bra{\partial_\mu R}(\Iop-\ket{R}\bra{R})\ket{\partial_\nu R}.
 \label{eq:qrr}
\end{equation}
Its real symmetric part is the positive-semidefinite right-state metric.}

\HL{Away from the EP, consider a smooth family of right eigenstates $|R(\boldsymbol{\lambda})\rangle$ of $\hat H(\boldsymbol{\lambda})$, where $\boldsymbol{\lambda}$ denotes real parameters. Right and left eigenvectors satisfy $\hat H|R\rangle=E|R\rangle$ and $\langle L|\hat H=E\langle L|$, respectively. For a non-Hermitian Hamiltonian, the left eigenvector $\langle L|$ generally differs from the Hermitian adjoint $\langle R|$ of $|R\rangle$.

We apply the geometric construction for normalized states~\cite{PV80} to the right-state family, using the fixed physical inner product and $\langle R|R\rangle=1$. The resulting \emph{right--right} quantum geometric tensor~\cite{HOE24} is
\begin{equation}
	Q_{\mu\nu}^{RR}
	:=
	\langle\partial_\mu R|
	\bigl(\Iop-|R\rangle\langle R|\bigr)
	|\partial_\nu R\rangle .
	\label{eq:right_right_tensor}
\end{equation}
Here $\partial_\mu:=\partial/\partial\lambda^\mu$, and $\langle\partial_\mu R|$ is the Hermitian adjoint of $|\partial_\mu R\rangle$. Thus both entries in the inner product originate from the right eigenstate, which explains the label $RR$. The orthogonal projector removes the component of the normalized-state variation associated with its arbitrary phase. The real part, $g_{\mu\nu}^{RR}:=\operatorname{Re}Q_{\mu\nu}^{RR}$, is the positive-semidefinite metric describing phase-independent changes of the normalized right-state profile.}

Equation~\eqref{eq:normalized-differential} shows that, when the eigenvalue is used as the local coordinate and the EP limit is taken, $g_E^{RR}$ is precisely the coefficient of this metric in the complex-eigenvalue plane, as expressed by Eq.~\eqref{eq:metric-complex-plane}. That equation is the local quadratic form associated with an arbitrary complex eigenvalue displacement $dE$. A particular experiment samples this form only along the eigenvalue trajectory generated by its available control parameters; $E_{\mathrm R}$ and $E_{\mathrm I}$ are the two real coordinates used to represent that displacement.

\HL{The metric also admits a local unitary interpretation. For an individual normalized right-state curve that is smooth in a real coordinate, its infinitesimal change can be represented by a Hermitian generator whose variance equals the metric along that coordinate. This is the state-transport interpretation discussed for Hermitian Hamiltonians in Ref.~\cite{BG13}. The generator is determined by the eigenstate derivative and is generally different from the perturbation operator $\hat H_1$. It describes a mapping between normalized states, without assuming unitary physical evolution or a common unitary transformation of the entire eigenbasis. At the EP, a smooth real coordinate along the complex-eigenvalue trajectory provides this interpretation; the singular dependence on the original control parameter is discussed in Sec.~\ref{sec:fisher}.}

\subsection{Scope within non-Hermitian geometry}
Biorthogonal tensors involving both left and right eigenvectors provide distinct geometric quantities that need not be positive and can govern observables different from those described by Eq.~\eqref{eq:right_right_tensor}~\cite{HOE24,YVH24,HOE25}. At an EP their conventional normalization becomes singular because the coalesced left and right eigenstates are self-orthogonal~\cite{Moiseyev11}. Petermann factors and phase rigidities quantify this spectral nonorthogonality and its consequences for eigenvalue conditioning and excess-noise amplification \cite{Petermann79,Siegman89a,Wiersig23,HS24,KWS25}. By contrast, $g_E^{RR}$ measures deformation of a unit-normalized right-state profile. It therefore isolates one positive sector of the broader non-Hermitian geometry; Eq.~\eqref{eq:central} does not imply that $\zeta$ determines the complete biorthogonal response.

\HL{An information geometry based on an associated dual state constructed from a biorthogonal eigenbasis was developed in Ref.~\cite{BG13}. The present right--right construction uses the ordinary Hermitian adjoint in the fixed physical inner product that defines normalization and orthogonality of the mode profiles. With this choice, the metric of a family of normalized pure quantum states is related to the standard quantum Fisher information, as discussed in Sec.~\ref{sec:fisher}. Once the physical inner product is fixed, $g_E^{RR}$ is invariant under unitary changes of basis.}

Biorthogonal geometry can also govern amplitude changes that are not captured by the normalized right-mode metric considered here. The imaginary part of the non-Hermitian Berry phase can produce geometric amplification or attenuation during adiabatic evolution. Under suitable conditions, this amplification is determined by Petermann factors at the endpoints of the parameter path~\cite{OS25}. For nondegenerate eigenvalues, the square root of the Petermann factor gives the spectral response strength~\cite{Wiersig23b,KWS25}.

\section{Parameter metric and Fisher information}
\label{sec:fisher}

For a generic branch,
\begin{equation}
 \delta E_j=\epsilon^{1/n}\Delta E_j+\Order(\epsilon^{2/n}).
 \label{eq:puiseux-again}
\end{equation}
\HL{The control-parameter metric is the $\epsilon\epsilon$ component of Eq.~\eqref{eq:right_right_tensor}, evaluated for $|R\rangle =|\phi_j(\epsilon)\rangle$. Along a generic branch, its leading behavior as $\epsilon\to0$ is
\begin{align}
 g_{\epsilon\epsilon}^{RR,(j)}
 &= g_E^{RR}\left|\frac{dE_j}{d\epsilon}\right|^2[1+o(1)]
 \notag\\
 &=\frac{g_E^{RR}|\Delta E_j|^2}{n^2}
 \epsilon^{-2(n-1)/n}[1+o(1)].
 \label{eq:metric-divergence}
\end{align}}
The divergence therefore originates entirely from the singular Jacobian of the Puiseux map~\eqref{eq:puiseux-again}; the intrinsic metric $g_E^{RR}$ itself remains finite. Equation~\eqref{eq:metric-divergence}, which contains the actual branch coefficient $\Delta E_j$, is the relevant expression for a specified perturbation.

If $\ket{\phi_j(\epsilon)}$ is prepared as a pure quantum state and $\epsilon$ is encoded only in that state, the Fubini--Study metric determines the quantum Fisher information \cite{BC94,Paris09},
\begin{equation}
 \mathcal F_{Q,\epsilon}^{(j)}=4g_{\epsilon\epsilon}^{RR,(j)}.
 \label{eq:qfi-metric}
\end{equation}
\HL{This identity gives the quantum Fisher information of the specified family of prepared pure states. At a fixed parameter value, it is the maximum classical Fisher information over measurements on that state family; a particular readout satisfies $F_{C,\epsilon}^{(j)}\leq F_{Q,\epsilon}^{(j)}$~\cite{BC94,Paris09}. Here $F_{C,\epsilon}^{(j)}$ is the Fisher information of the readout's outcome distribution. Attaining the quantum Fisher information requires an appropriate measurement, while comparisons at fixed experimental resources must also include the cost of state preparation and, when relevant, the probability of successful postselection.}
In particular, an enhanced eigenvalue splitting need not imply improved estimation precision~\cite{Langbein18}. Assessing the attainable precision requires a model of the probe preparation, input-output dynamics, relevant gain and loss channels, and the measurement protocol, including its classical or quantum noise~\cite{LC18,ZSH19,CJL19,DWC23,WR26}. The driven response of a given EP can also exhibit different effective response orders depending on the excitation and detection channels~\cite{HKC22}.

\rem{For a classical wave system, $g_{\epsilon\epsilon}^{RR}$ quantifies the squared rate of change of the unit-normalized complex mode profile with respect to $\epsilon$, after removal of the arbitrary global phase. It is a geometric property of the mode, whereas Fisher information is a property of the probability distribution of measurement outcomes. That distribution depends on how the system is excited, which observables are measured, and the noise statistics. Consequently, there is no universal proportionality between the classical Fisher information and $g_{\epsilon\epsilon}^{RR}$: the intrinsic response strengths characterize spectral and mode-profile changes, but additional dynamical and statistical information is needed to determine the attainable measurement precision.}

\HL{For a classical wave system, $g_{\epsilon\epsilon}^{RR}$ quantifies the squared rate of change of the unit-normalized complex mode profile, after removal of its arbitrary global phase. Fisher information is likewise geometric: it defines the Fisher--Rao metric on the parameter manifold of a specified statistical model~\cite{BH09}. In its Hilbert-space representation, the vectors are square roots of probability distributions and need not coincide with the physical complex mode profiles. For a sensing experiment, the relevant family of outcome distributions depends on the excitation, measured observables, and noise statistics. Relating its Fisher--Rao metric to $g_{\epsilon\epsilon}^{RR}$ therefore requires specifying this measurement model. A universal proportionality does not follow from the normalized mode geometry alone, and determining the attainable precision requires dynamical and statistical information beyond the intrinsic response strengths; see, e.g., Ref.~\cite{WR26}.}

\section{Physical consequences and examples}
\label{sec:examples}

\subsection{Second-order exceptional point}
Consider
\begin{equation}
 \Hop_0\defeq E_0\Iop+
 \begin{pmatrix}
 0&A\\
 0&0
 \end{pmatrix},
 \qquad A\neq0.
 \label{eq:ep2-model}
\end{equation}
Here $E_{\EP}=E_0$, the coalesced state is $\ket{\psi_{\EP}}=(1,0)^{\mathsf T}$, and
\begin{equation}
 \Nop^{+}=
 \begin{pmatrix}
 0&0\\
 A^{-1}&0
 \end{pmatrix}.
 \label{eq:ep2-pinv}
\end{equation}
Consequently,
\begin{equation}
 \xi=|A|,
 \qquad
 g_E^{RR}=\frac{1}{|A|^2},
 \qquad
 \zeta=\frac{1}{|A|}.
 \label{eq:ep2-responses}
\end{equation}
The known relation $\xi\zeta=1$ for an $\EP_2$ \cite{Wiersig22} is equivalent to
\begin{equation}
 g_E^{RR}=\frac{1}{\xi^2}.
 \label{eq:ep2-metric-reciprocity}
\end{equation}
This is a compulsory tradeoff: increasing the maximal spectral splitting produced by a perturbation of fixed norm decreases the deformation of the normalized right state per unit eigenvalue displacement. Spectral amplification and intrinsic profile deformation cannot be optimized independently at a second-order EP.

\subsection{Higher-order asymmetric chain}
In an orthonormal basis, consider
\begin{equation}
 \Nop\defeq\sum_{k=1}^{n-1}A_k\ket{k}\bra{k+1},
 \qquad A_k\neq0.
 \label{eq:chain}
\end{equation}
The corresponding Hamiltonian, with eigenvalue zero, can also be viewed as the nonperiodic, fully asymmetric limit of a Hatano--Nelson chain~\cite{HN96}. It describes unidirectional nearest-neighbor hopping along a tight-binding chain with inhomogeneous hopping amplitudes~$A_k$.
The coalesced state is $\ket{\psi_{\EP}}=\ket{1}$ and the spectral response strength is according to Eq.~\eqref{eq:xi}
\begin{equation}
 \xi=\norm{\Nop^{n-1}}_2
 =\prod_{k=1}^{n-1}|A_k|.
 \label{eq:chain-xi}
\end{equation}
Because $\Nop\ket{2}=A_1\ket{1}$, the vector $A_1^{-1}\ket{2}$ solves $\Nop\ket{x}=\ket{\psi_{\EP}}$ and is orthogonal to $\ker\Nop$. The minimum-norm characterization of the Moore--Penrose inverse therefore gives
\begin{equation}
 \Nop^{+}\ket{\psi_{\EP}}=\frac{1}{A_1}\ket{2},
 \label{eq:chain-pinv}
\end{equation}
and hence with Eqs.~\eqref{eq:gE} and~\eqref{eq:central}
\begin{equation}
 g_E^{RR}=\frac{1}{|A_1|^2},
 \qquad
 \zeta=\frac{\prod_{k=1}^{n-1}|A_k|}{|A_1|^n}.
 \label{eq:chain-responses}
\end{equation}
For uniform couplings, $A_k=A$, this reduces to $\xi=|A|^{n-1}$ and $\zeta=|A|^{-1}$, in agreement with Ref.~\cite{Wiersig22}.

Reference~\cite{Wiersig22} established that the two response strengths are not subject to a universal reciprocal relation at higher-order EPs and illustrated their independence numerically. For an $\EP_3$, the asymmetric chain provides an explicit family with fixed spectral response strength and tunable eigenstate response strength. Let
\begin{equation}
 A_1\defeq s,
 \qquad
 A_2\defeq\frac{C}{s},
 \qquad sC\neq0.
 \label{eq:ep3-parametrization}
\end{equation}
Then
\begin{equation}
 \xi=|C|,
 \qquad
 g_E^{RR}=\frac{1}{|s|^2},
 \qquad
 \zeta=\frac{|C|}{|s|^3}.
 \label{eq:ep3-fixed-xi}
\end{equation}
Thus the spectral response strength can remain fixed while the right-state metric and eigenstate response strength vary parametrically. Higher-order EPs therefore permit independent tuning of spectral and profile response at the level of the Hamiltonian, subject to the coupling and perturbation constraints of a particular physical implementation.

A regime in which both the spectral and eigenstate response strengths are simultaneously enhanced could enable multimodal EP-based sensors that amplify complementary signatures of the same perturbation. In such systems, a weak stimulus would induce both a pronounced frequency splitting and a strong change of the eigenstate, for example in its polarization, spatial profile, or output-port distribution. 
Joint spectral and mode-profile measurements may provide complementary experimental readouts. However, because the leading eigenstate deformation is fixed by the complex eigenvalue displacement according to Eq.~\eqref{eq:pseudoinverse-state-response}, any additional discrimination of perturbation directions must rely on information beyond this common leading response, such as higher-order corrections or additional dynamical observables.

Conversely, EPs with simultaneously reduced spectral and eigenstate response strengths could provide a route toward robust non-Hermitian devices. Such systems would retain the characteristic EP structure while suppressing both resonance shifts and mode-profile distortions caused by weak disorder or environmental fluctuations. This regime may therefore be useful for stable reference modes, mode-conversion schemes, or other EP-based functionalities in which robustness, rather than enhanced sensitivity, is the primary objective.

\section{Conclusion}
\label{sec:conclusion}
We have shown that the leading spectral and eigenstate response strengths at an EP obey an exact geometric factorization. For a specified perturbation, the scalar $\gamma(\Hop_1)$ determines the leading eigenvalue splitting, while the universal tangent $\Nop^+\ket{\psi_{\EP}}$ converts that eigenvalue displacement into deformation of the right eigenstate. Optimization over perturbations gives $\zeta=(g_E^{RR})^{n/2}\xi$. The same factorization persists for restricted perturbation classes, with the accessible spectral strength replacing the unrestricted one.

The complex eigenvalue acts as a local uniformizing coordinate: the right-state metric $g_E^{RR}$ is finite at the EP even though its pullback to a regular control parameter diverges along a generic perturbation. At a second-order EP the metric and spectral strength are reciprocally constrained, whereas higher-order EPs permit independent tuning. The same Fubini--Study metric describes unit-normalized right-state profiles in both quantum and classical wave systems, once a fixed positive-definite inner product is
specified. The distinction lies in its physical interpretation: when the normalized eigenvector represents a prepared pure quantum state, the metric with respect to a real control parameter equals one quarter of the corresponding quantum Fisher information. This identification does not by itself determine the information accessible in an open quantum or classical wave experiment, which additionally depends on preparation, dynamics, detection, and noise.

For nondegenerate states, Ref.~\cite{HS24} related eigenvalue conditioning to spectral correlations and geometric information encoded in phase rigidity and the Petermann factor. The present result is complementary: it connects spectral response at an EP to the positive right-state metric governing state-profile deformation. A uniform response theory that treats defective and nondefective spectral scenarios on the same footing has recently been developed in Ref.~\cite{BS25}. This framework may provide a route to extending the geometric factorization beyond isolated single-block EPs, including fragmented and multiblock degeneracies~\cite{BS25b,SST26}. 

We speculate that the factorization may be useful beyond providing a reinterpretation of existing response strengths. It suggests separating EP-device design into two questions: how strongly an admissible perturbation moves the spectrum, and how efficiently a given spectral displacement deforms the observable state profile. The first can depend strongly on reciprocity, locality, or fabrication constraints, while the second is fixed by the unperturbed right-state geometry. Independent determinations of $\xi$ and $\zeta$ could therefore yield $g_E^{RR}=(\zeta/\xi)^{2/n}$ directly, without mapping the eigenvector throughout a multidimensional family of external control parameters. 


\section*{Data Availability}
No research data or software were generated. All information supporting the results is contained in the article.

\section*{AI Use Disclosure}
\HL{The author used OpenAI's ChatGPT to assist with manuscript organization, language editing, LaTeX preparation, and examination of intermediate algebraic steps. The author formulated and directed the prompts, independently checked all derivations and cited sources, critically evaluated and revised all generated material, and takes full responsibility for the content of the manuscript.}

\appendix

\section{Moore--Penrose inverse}
\label{app:mp}
The operator $\Nop$ is singular and has no ordinary inverse. Its Moore--Penrose inverse $\Nop^{+}$ is the unique operator satisfying~\cite{Penrose55,BG03}
\begin{align}
 \Nop\Nop^{+}\Nop&=\Nop,
 &\Nop^{+}\Nop\Nop^{+}&=\Nop^{+},
 \label{eq:penrose-a}\\
 (\Nop\Nop^{+})^\dagger&=\Nop\Nop^{+},
 &(\Nop^{+}\Nop)^\dagger&=\Nop^{+}\Nop.
 \label{eq:penrose-b}
\end{align}
The operators $\Nop\Nop^{+}$ and $\Nop^{+}\Nop$ are therefore the orthogonal projectors onto $\ran\Nop$ and $\ran\Nop^\dagger$, respectively. 

In finite dimensions, $\ran\Nop^\dagger=(\ker\Nop)^\perp$. Indeed, a vector $\ket{y}$ is orthogonal to every vector $\Nop^\dagger\ket{x}$ if and only if 
\begin{equation}
\braket{y}{\Nop^\dagger x}=\braket{\Nop y}{x}=0
\end{equation}
for every $\ket{x}$, which is equivalent to $\Nop\ket{y}=0$. Hence $(\ran\Nop^\dagger)^\perp=\ker\Nop$, and taking orthogonal complements gives the stated identity.

The single-block assumption means that the geometric multiplicity is one, so $\dim\ker\Nop=1$ and 
\begin{equation}
\ker\Nop=\Span\{\ket{\psi_{\EP}}\}. 
\end{equation}
Moreover, $\ran\Nop^{n-1}$ is nonzero and lies in $\ker\Nop$ because $\Nop^n=0$. It must therefore equal $\ker\Nop$. Since $\Nop^{n-1}=\Nop\Nop^{n-2}$, one also has $\ran\Nop^{n-1}\subseteq\ran\Nop$, which proves $\ket{\psi_{\EP}}\in\ran\Nop$. Consequently,
\begin{equation}
 \Nop\Nop^{+}\ket{\psi_{\EP}}
 =\ket{\psi_{\EP}}.
 \label{eq:mp-right-inverse}
\end{equation}
Moreover, $\Nop^{+}\ket{\psi_{\EP}}\in(\ker\Nop)^\perp$, so it is orthogonal to $\ket{\psi_{\EP}}$.

Every solution of
\begin{equation}
 \Nop\ket{x}=\ket{\psi_{\EP}}
 \label{eq:inverse-problem}
\end{equation}
differs from $\Nop^{+}\ket{\psi_{\EP}}$ by a vector from $\ker\Nop$. As noted above, the single-block EP has geometric multiplicity one, so this null space is one dimensional and is spanned by $\ket{\psi_{\EP}}$. Therefore,
\begin{equation}
 \ket{x}=\Nop^{+}\ket{\psi_{\EP}}
 +a\ket{\psi_{\EP}}.
 \label{eq:general-solution}
\end{equation}
The two terms are orthogonal, and therefore
\begin{equation}
 \norm{x}_2^2
 =\norm{\Nop^{+}\ket{\psi_{\EP}}}_2^2+|a|^2.
 \label{eq:min-norm}
\end{equation}
Thus the Moore--Penrose inverse gives the unique solution orthogonal to the coalesced state and, equivalently, the solution of minimum norm obtained for $a=0$. The removed parallel component affects only normalization and phase at first order and therefore does not enter the metric at the EP.

\section{Matrix formulation of the right-mode metric}
\label{app:matrix}

The orthogonal projector onto the one-dimensional coalesced eigenspace is
\begin{equation}
 \Pop_{\EP}\defeq\proj{\psi_{\EP}}.
 \label{eq:ep-projector}
\end{equation}
The projector properties in Appendix~\ref{app:mp} imply that $\Iop-\Nop^{+}\Nop$ is the orthogonal projector onto $\ker\Nop$. Since $\ker\Nop=\Span\{\ket{\psi_{\EP}}\}$, it follows that
\begin{equation}
\Pop_{\EP}=\Iop-\Nop^{+}\Nop, 
\label{eq:ep-projectorN}
\end{equation}
so the projector can be constructed from $\Nop$ alone.

Multiplication by $\Pop_{\EP}$ selects the action of the Moore--Penrose inverse on the coalesced eigenvector: $\Nop^{+}\Pop_{\EP}=(\Nop^{+}\ket{\psi_{\EP}})\bra{\psi_{\EP}}$. This operator has rank one. The spectral norm of a rank-one dyad $\ket{a}\bra{b}$ is $\norm{a}_2\norm{b}_2$; using $\norm{\psi_{\EP}}_2=1$ and Eq.~\eqref{eq:gE} therefore gives
\begin{equation}
 g_E^{RR}=\norm{\Nop^{+}\Pop_{\EP}}_2^2.
 \label{eq:matrix-norm-gE}
\end{equation}
Together with Eq.~\eqref{eq:ep-projectorN}, Eq.~\eqref{eq:matrix-norm-gE} permits $g_E^{RR}$ to be evaluated entirely from $\Nop$ and its Moore--Penrose inverse, without separately extracting a normalized EP eigenvector.

The construction is covariant under a unitary change of the physical Hilbert-space basis. For a unitary operator~$\hat{U}$~\cite{Penrose55},
\begin{equation}
 (\hat{U}\Nop\hat{U}^\dagger)^{+}
 =\hat{U}\Nop^{+}\hat{U}^\dagger.
 \label{eq:unitary-covariance}
\end{equation}
Accordingly, $g_E^{RR}$ is invariant under unitary basis transformations. It need not be invariant under a nonunitary similarity transformation, because both the Moore--Penrose inverse and the projective right-mode metric refer to the physical Hilbert-space inner product.

\section{Equivalence to the formulation with Jordan vectors}
\label{app:jordan}

For comparison with Ref.~\cite{Wiersig22}, let the second Jordan vector $\ket{j_2}$ satisfy
\begin{equation}
	\Nop\ket{j_2}=\ket{\psi_{\EP}}.
	\label{eq:jordan-vector}
\end{equation}
The eigenstate response strength in that formulation is
\begin{equation}
	\zeta=\left(
	\norm{j_2}_2^2
	-|\braket{\psi_{\EP}}{j_2}|^2
	\right)^{n/2}\xi.
	\label{eq:jordan-zeta}
\end{equation}
We use the orthogonalization freedom~\cite{Wiersig22} to project $\ket{j_2}$ orthogonally to the coalesced state,
\begin{equation}
	\ket{j_2'}\defeq
	(\Iop-\proj{\psi_{\EP}})\ket{j_2}.
	\label{eq:q-definition}
\end{equation}
Since $\Nop\ket{\psi_{\EP}}=0$,
\begin{equation}
	\Nop\ket{j_2'}=\ket{\psi_{\EP}},
	\qquad
	\braket{\psi_{\EP}}{j_2'}=0.
	\label{eq:q-conditions}
\end{equation}
Since $\ket{j_2'}\perp\ker\Nop$, one has $\Nop^+\Nop\ket{j_2'}=\ket{j_2'}$ and therefore
\begin{equation}
	\ket{j_2'}=\Nop^{+}\ket{\psi_{\EP}}.
	\label{eq:q-pinv}
\end{equation}
The decomposition
$|j_2\rangle = |j_2'\rangle
+ \langle\psi_{\mathrm{EP}}|j_2\rangle
|\psi_{\mathrm{EP}}\rangle$
is orthogonal. Since
$\langle\psi_{\mathrm{EP}}|\psi_{\mathrm{EP}}\rangle=1$,
the Pythagorean identity gives
\begin{equation}
	\begin{aligned}
		\|j_2\|_2^2
		- \bigl|\langle\psi_{\mathrm{EP}}|j_2\rangle\bigr|^2
		&= \|j_2'\|_2^2 \\
		&= \bigl\|\hat{N}^{+}|\psi_{\mathrm{EP}}\rangle\bigr\|_2^2 \\
		&= g_E^{RR}.
	\end{aligned}
\end{equation}
\HL{Substitution into Eq.~\eqref{eq:jordan-zeta} gives Eq.~\eqref{eq:central}, recovering exactly the eigenstate response strength introduced in Ref.~\cite{Wiersig22}. The additional identification established in Sec.~\ref{sec:intrinsic-metric} is that the squared orthogonal norm in Eq.~\eqref{eq:jordan-zeta} is the local metric of unit-normalized right eigenstates in the complex-eigenvalue coordinate. Equation~\eqref{eq:gE-operational} expresses this metric through overlaps of the perturbed eigenstates and their eigenvalue displacements, while Sec.~\ref{sec:fisher} relates it to the divergent metric with respect to a regular control parameter.}

%

\end{document}